\documentclass[11pt, a4paper]{article}

\usepackage[a4paper, margin=2.3cm]{geometry}
\usepackage[T1]{fontenc}
\usepackage{lmodern}

\usepackage[english]{babel}
\usepackage{amsmath, amssymb, mathtools, mathrsfs}
\usepackage{booktabs}
\usepackage{hyperref}

\hypersetup{
    colorlinks=true,
    linkcolor=blue,
    urlcolor=blue,
    citecolor=blue
}

\title{\textbf{Learning as an Anisotropic Fixed Point of Gradient-Induced Geometry:\\
Depth Coarse-Graining, Weight--Activity Duality, and Stability of the Lifted Tensor}}

\author{Claudio Nordio\\[0.25em]
\small \textit{Independent Researcher}}

\date{December 2, 2026}

\begin{document}

\maketitle

\begin{abstract}
\noindent Building on the collective-field Gram hierarchy introduced in Ref.~\cite{Nordio2026P1}, the geometric phase-transition interpretation of feature learning \cite{LePeraNordio2026P2}, and the endpoint-typed operator foundation developed in Ref.~\cite{Nordio2026N1}, we formulate a mathematically controlled version of the conjecture that representation learning corresponds to reaching a non-trivial anisotropic fixed point under depth coarse-graining. The physical object required to stabilize is not an individual local Gram matrix, but the full target-active lifted operator constructed from the tensor product between backward error visibility and forward state survival, trace-normalized to remove a common scalar dilation. Analyzing Weight--Activity (WA) duality within gradient-descent dynamics, we show that while the activity$\to$weight direction admits an exact minimal-norm solution, the weight$\to$activity direction obtained via the Moore--Penrose pseudoinverse is exact only on the update component lying inside the Jacobian range, reducing otherwise to a least-squares projection onto the transportable subspace. Relative to an external task-defined output projector $Q_r$, the orthogonal residual identifies the transverse forcing capable of rotating the transportable support; its vanishing under backward richness therefore provides a testable microscopic condition for support closure. To first order and within a fixed activation chamber, we prove that parallel transport of the critical projector, polar intertwining, and conformal neutrality are sufficient to preserve strain shape under $1\to K$ sublayer refinement, up to a scalar renormalization of the learning rate interpreted as a running dynamical coupling. We further show that conformal neutrality of single-sample self-Grams does not force global isotropy of the lifted operator, because relational anisotropy survives in cross-sample blocks via relative holonomies, and that shared multi-sample weight updates directly generate---through the Leibniz rule---a double-masked cross-sample superoperator of the form $\widetilde{\Sigma}^{\lambda\mu}\otimes T^{\lambda\mu}$. We introduce block channel and gradient-kernel lifted-coherence conditions alongside a sufficient and directly testable closure taxonomy of three microscopic defects (transverse WA leakage, gating leakage, and residual-weighted source/lifted leakage) ensuring invariance of the normalized lifted tensor under the specified depth blocking when paired with coupling renormalization and proportional block-sum weights. Finally, we give a concise proof that universal metric exactness of WA strain maps rigidly characterizes covariant conformality on the critical bundle (\emph{WA conformal rigidity}), leading under boundary target anchoring to faithful local preservation of the target-induced metric.
\end{abstract}

\section{Geometric thesis and separation between exact identities and conjecture}
\label{sec:tesi_geometrica}

Vanishing of the temporal gradient or of the training residual does not by itself imply that the internal representation of a deep network has reached a stable geometric organization across depth. A network can interpolate training data perfectly in a quasi-lazy regime \cite{Jacot2018,Chizat2019} without developing a task-adapted internal geometry. Conversely, as shown at the level of collective sample fields in Ref.~\cite{Nordio2026P1} and within the renormalization-group (RG) framework of Refs.~\cite{LePeraNordio2026P2,Nordio2026N1}, starting from three hidden layers gradient descent inevitably couples backward conjugate fields to weight-induced Gram metrics, modifying both forward and backward endpoint-synchronized transports through local Jacobians. What we call \emph{learned geometry} is therefore an intrinsically bidirectional, multi-sample operator.

The central thesis isolated in this work is the following.

\begin{quote}
\textbf{Conjecture (Anisotropic depth fixed point).} \textit{A representation has reached a geometrically learned regime when its trace-normalized target-active lifted operator is invariant under a specified depth coarse-graining:}
\begin{equation}
\boxed{
\mathscr{R}_b\!\left[\widehat{\mathbf{C}}_{\mathcal{T},\star}\right]
=\widehat{\mathbf{C}}_{\mathcal{T},\star},
\qquad
\widehat{\mathbf{C}}_{\mathcal{T},\star}
\neq \frac{\mathbf{P}_{\mathcal{T}}}{d_{\mathcal{T}}}.
}
\label{eq:main_fixed_point_conjecture}
\end{equation}
\textit{The second requirement distinguishes an ordered learned fixed point from the trivial target-isotropic branch.}
\end{quote}

Depth coarse-graining $\mathscr{R}_b$ is the fundamental RG operation. Throughout this paper, the inverse $1\to K$ factorization of a coarse block into $K$ sublayers is used strictly as a \emph{microscopic consistency test}: if a representation genuinely sits at an RG fixed point, a finer microscopic resolution must reduce back to the same effective geometry once dynamical couplings and block weights are consistently matched. We never assume that $\mathscr{R}_b$ admits a global inverse: outside the critical sector, ReLU masks typically introduce nontrivial kernels and irreversible loss of bulk information.

From the outset, it is essential to keep three logical levels distinct:
\begin{enumerate}
    \item \textbf{Exact kinematics:} endpoint-typed definitions of local Jacobians, endpoint Grams, the positive lifted operator \cite{Nordio2026N1}, and the double-masked multi-sample gradient kernel induced by the Leibniz rule;
    \item \textbf{Sufficient local theorems and rigidity characterizations:} minimal-norm Weight--Activity duality, constant-rank range-projector variations, Gram strains, conformal critical-bundle transport, $1\to K$ strain factorization, invariance under specified depth blocking, and WA conformal rigidity;
    \item \textbf{Global dynamical conjecture:} ordinary gradient descent drives the network toward an anisotropic fixed point of $\widehat{\mathbf{C}}_{\mathcal{T}}$, and such a fixed point underpins robust out-of-sample generalization.
\end{enumerate}
Maintaining this separation prevents conflating proved algebraic identities with global dynamical claims that require statistical closures or direct numerical verification.

\section{Endpoint-typed formalism and the lifted operator}
\label{sec:formalismo_lifted}

Following the endpoint-typed architecture established in Ref.~\cite{Nordio2026N1}, we consider a real feed-forward network with layers $r=1,\ldots,L$, representation spaces $V_r$ (with input space $V_0$ and output space $V_L$), and training samples $\mu,\nu\in\{1,\ldots,M\}$. Within a fixed ReLU activation chamber, the local Jacobian on sample $\mu$ reads
\begin{equation}
J_r^\mu=A_r^\mu W_r:V_{r-1}\longrightarrow V_r,
\qquad
A_r^\mu=\operatorname{diag}\!\bigl(\phi'(\nu_r^\mu)\bigr).
\label{eq:sample_jacobian}
\end{equation}
Dependence on the sample index $\mu$ is structural: ReLU masks $A_r^\mu$ and hence effective layer Jacobians are in general sample dependent \cite{Nordio2026P1}.

We define cumulative propagators from the fixed endpoints to cut $r$,
\begin{equation}
F_{r-1}^\mu:V_0\longrightarrow V_{r-1},
\qquad
B_r^\mu:V_L\longrightarrow V_r,
\label{eq:cumulative_propagators}
\end{equation}
where $B_r^\mu$ incorporates the local mask $A_r^\mu$ at cut $r$ (so that $A_r^\mu B_r^\mu=B_r^\mu$, consistent with Ref.~\cite{Nordio2026N1}), ensuring that the forward state and masked backward error field take the form
\begin{equation}
u_{r-1}^\mu=F_{r-1}^\mu u_0^\mu,
\qquad
c_r^\mu=B_r^\mu b_L^\mu.
\label{eq:endpoint_states}
\end{equation}
For a fixed scalar readout $b_L^\mu\equiv b_L$, whereas for multi-dimensional outputs any sample dependence at the readout boundary is retained in $b_L^\mu$. The endpoint-synchronized Gram blocks are
\begin{align}
T_r^{\mu\nu}&:=(F_{r-1}^\mu)^T F_{r-1}^\nu\in\operatorname{End}(V_0),\nonumber\\
\Sigma_r^{\mu\nu}&:=(B_r^\mu)^T B_r^\nu\in\operatorname{End}(V_L).
\label{eq:endpoint_grams}
\end{align}
The lifted channel associated with cut $r$ on the global endpoint space $\mathscr{H}=\mathbb{R}^M\otimes(V_L\otimes V_0)$ is the positive semidefinite block-Gram operator \cite{Nordio2026N1}:
\begin{equation}
\mathbf{C}_r=\bigl[\mathcal{C}_r^{\mu\nu}\bigr]_{\mu,\nu=1}^M\succeq 0,
\qquad
\mathcal{C}_r^{\mu\nu}=\Sigma_r^{\mu\nu}\otimes T_r^{\mu\nu}.
\label{eq:lifted_channel}
\end{equation}
Equivalently, setting $\Phi_r^\mu:=B_r^\mu\otimes F_{r-1}^\mu$ yields the manifestly positive Gram factorization $\mathcal{C}_r^{\mu\nu}=(\Phi_r^\mu)^T\Phi_r^\nu$.

Rather than committing to a single layer-normalization convention (such as the uniform choice $w_r=1/N$ used in Refs.~\cite{LePeraNordio2026P2,Nordio2026N1}), we define the depth-aggregated lifted operator with general positive depth weights:
\begin{equation}
\mathbf{C}=\sum_{r=1}^L w_r\mathbf{C}_r,
\qquad w_r>0,
\label{eq:global_lifted_operator}
\end{equation}
noting that any overall scalar factor in $w_r$ cancels upon trace normalization.

Let $\mathbf{P}_{\mathcal{T}}$ be an orthogonal projector onto a documented target-active sector of $\mathscr{H}$, with $Z:=\operatorname{Tr}(\mathbf{P}_{\mathcal{T}}\mathbf{C}\mathbf{P}_{\mathcal{T}})>0$. We define
\begin{equation}
\mathbf{C}_{\mathcal{T}}:=\mathbf{P}_{\mathcal{T}}\mathbf{C}\mathbf{P}_{\mathcal{T}},
\qquad
Z:=\operatorname{Tr}\mathbf{C}_{\mathcal{T}},
\qquad
\widehat{\mathbf{C}}_{\mathcal{T}}:=\frac{\mathbf{C}_{\mathcal{T}}}{Z}.
\label{eq:normalized_lifted_operator}
\end{equation}
The uniform target-isotropic reference state is
\begin{equation}
\widehat{\mathbf{C}}_{\mathcal{T},0}=\frac{\mathbf{P}_{\mathcal{T}}}{d_{\mathcal{T}}},
\qquad
d_{\mathcal{T}}:=\operatorname{Tr}\mathbf{P}_{\mathcal{T}}.
\label{eq:isotropic_branch}
\end{equation}
By contrast, the learned regime of interest is anisotropic ($\widehat{\mathbf{C}}_{\mathcal{T},\star}\neq\mathbf{P}_{\mathcal{T}}/d_{\mathcal{T}}$), exhibiting a non-uniform eigenvalue distribution and/or a structured eigenspace orientation within the target-active sector.

\subsection{Local metric neutrality does not imply global isotropy}
\label{subsec:neutralita_vs_isotropia}

For each sample $\mu$, define the incoming and outgoing local self-Grams \cite{Nordio2026N1}:
\begin{equation}
G_r^{-,\mu}:=(J_r^\mu)^T J_r^\mu,
\qquad
G_r^{+,\mu}:=J_r^\mu(J_r^\mu)^T.
\label{eq:local_self_grams}
\end{equation}
Let $P_{r-1}^\mu$ denote the local projector onto the critical sector of sample $\mu$. We call the condition
\begin{equation}
P_{r-1}^\mu G_r^{-,\mu}P_{r-1}^\mu
=\tau_r^\mu P_{r-1}^\mu,
\qquad \tau_r^\mu>0,
\label{eq:local_conformal_neutrality}
\end{equation}
\emph{local metric neutrality} or \emph{conformality}. Physically, Eq.~\eqref{eq:local_conformal_neutrality} states that on the critical subspace of an individual sample, layer $r$ introduces no internal shape distortion, acting purely as a scalar dilation combined with an isometric frame transport.

Crucially, Eq.~\eqref{eq:local_conformal_neutrality} does \emph{not} force the lifted operator $\mathbf{C}$ to be isotropic. Off-diagonal blocks $\mu\neq\nu$ depend on the cross-Grams
\begin{equation}
(J_r^\mu)^T J_r^\nu,
\qquad
J_r^\mu(J_r^\nu)^T,
\label{eq:cross_grams}
\end{equation}
which retain relative polar orientations and ReLU co-activation patterns \cite{Nordio2026P1} across distinct sample trajectories. Consequently, the multi-sample lifted geometry can sustain rich relational anisotropy even when every individual self-Gram is locally conformal on its own critical support.

\section{Polar decomposition and critical-bundle transport}
\label{sec:decomposizione_polare}

We briefly recall the polar kinematics established in Ref.~\cite{Nordio2026N1}, temporarily suppressing the sample index $\mu$. On the relevant active support, the polar decomposition of $J_r$ reads
\begin{equation}
J_r=U_r H_r,
\qquad
H_r=(J_r^T J_r)^{1/2}\ge 0,
\label{eq:polar_decomposition}
\end{equation}
where $U_r$ is the unique partial isometry mapping the initial support $\mathsf{S}_{r-1}^-=(\ker J_r)^\perp$ onto the final support $\mathsf{S}_r^+=\overline{\operatorname{Ran} J_r}$.

As proved via Riesz functional calculus in Ref.~\cite{Nordio2026N1}, covariant stationarity of a synchronized target-active operator possessing a critical spectral cluster isolated by a gap $\Delta_{\mathrm{gap}}>0$ induces parallel transport of the critical projector:
\begin{equation}
P_r=U_r P_{r-1} U_r^T,
\label{eq:parallel_projector}
\end{equation}
covariantly identifying critical subspaces across adjacent cuts. Notice that by construction $\operatorname{Ran} P_r\subseteq\operatorname{Ran} U_r=\operatorname{Ran} J_r$. Projector parallel transport alone, however, does not guarantee invariance of the critical bundle under the full Jacobian $J_r$, because the exact intertwining defect is \cite{Nordio2026N1}
\begin{equation}
J_r P_{r-1}-P_r J_r
=U_r[H_r,P_{r-1}].
\label{eq:intertwining_defect}
\end{equation}
Polar commutation,
\begin{equation}
[H_r,P_{r-1}]=0,
\label{eq:polar_intertwining}
\end{equation}
is therefore the necessary and sufficient additional condition (given Eq.~\eqref{eq:parallel_projector} on the isometric support) for $J_r$ to preserve the critical bundle. When Eq.~\eqref{eq:polar_intertwining} holds jointly with projected conformal neutrality,
\begin{equation}
P_{r-1}H_r^2 P_{r-1}=\tau_r P_{r-1},
\label{eq:critical_conformality}
\end{equation}
the Jacobian restricted to the critical bundle simplifies to scalar dilation times parallel transport:
\begin{equation}
J_r P_{r-1}=\sqrt{\tau_r}\,U_r P_{r-1}.
\label{eq:conformal_transport}
\end{equation}
Such conformal neutrality always refers to preservation of a critical geometry already selected by learning, not to remaining trapped near an isotropic initialization.

\section{Weight--Activity duality: exact formulation and pseudoinverse limit}
\label{sec:wa_duality}

Within a fixed ReLU chamber, a layer acts locally as $u_r=J_r u_{r-1}$, which is bilinear in the incoming activity and the effective Jacobian. Weight--Activity (WA) duality---originally introduced for static post-training perturbations in Ref.~\cite{Feng2023}---asks when an incoming activity perturbation $J\delta u$ (at fixed weights) and a weight perturbation $(\delta J)u$ (at fixed input $u$) produce indistinguishable local output shifts. Throughout training, ordinary gradient descent independently specifies and applies the weight update $\delta J$; WA duality serves as an analytical probe that decomposes the resulting output response on a given input, exposing a fundamental algebraic asymmetry between its two directions.

\subsection{Activity $\to$ Weight: exact minimal-norm solution}
\label{subsec:A_to_W}

Given a nonzero incoming state $u\neq 0$ and an incoming activity displacement $\delta u$, we seek a Jacobian variation $\delta J$ satisfying
\begin{equation}
\delta J\,u=J\,\delta u.
\label{eq:AtoW_constraint}
\end{equation}
The minimum-Frobenius-norm solution always exists, is unique, and has rank at most one:
\begin{equation}
\boxed{
\delta J_{A\to W}^{\min}
=\frac{(J\delta u)u^T}{\|u\|^2}.
}
\label{eq:AtoW_minimal}
\end{equation}
It satisfies Eq.~\eqref{eq:AtoW_constraint} identically and has squared Frobenius norm
\begin{equation}
\|\delta J_{A\to W}^{\min}\|_F^2
=\frac{\langle\delta u,G^-\delta u\rangle}{\|u\|^2},
\qquad G^-:=J^T J.
\label{eq:AtoW_norm}
\end{equation}
Equation~\eqref{eq:AtoW_norm} gives an operational meaning to the local pullback metric $G^-$: for activity displacements $\delta u$ of equal Euclidean length, the minimal quadratic weight cost required to emulate them depends on direction whenever the eigenvalues of $G^-$ are non-uniform.

\subsection{Weight $\to$ Activity: exactness only on the transportable part}
\label{subsec:W_to_A}

Conversely, let $\delta J$ be an actual Jacobian update and let
\begin{equation}
\delta u_{\mathrm{out}}:=(\delta J)u
\label{eq:delta_u_out_def}
\end{equation}
be the output shift it produces on $u$. The minimum-norm input activity variation that best reproduces $\delta u_{\mathrm{out}}$ is given by the Moore--Penrose pseudoinverse $J^+$:
\begin{equation}
\boxed{
\delta u_{W\to A}^{\min}:=J^+\delta u_{\mathrm{out}}.
}
\label{eq:WtoA_pseudoinverse}
\end{equation}
Because $J J^+=P_+$, where $P_+$ is the orthogonal projector onto $\operatorname{Ran} J$, applying $J$ yields
\begin{equation}
J\delta u_{W\to A}^{\min}
=P_+\delta u_{\mathrm{out}}.
\label{eq:WtoA_projection}
\end{equation}
Consequently, the Weight$\to$Activity direction of the duality is exact if and only if
\begin{equation}
\delta u_{\mathrm{out}}\in\operatorname{Ran} J.
\label{eq:exact_WA_condition}
\end{equation}
Otherwise, the pseudoinverse provides only a \emph{least-squares} approximation, reproducing the transportable component $P_+\delta u_{\mathrm{out}}$ while leaving an uncompensated orthogonal residual
\begin{equation}
\delta u_{\perp}:=(\mathbb{I}-P_+)\delta u_{\mathrm{out}}.
\label{eq:WA_residual}
\end{equation}

For a single-sample gradient-descent contribution in a fixed ReLU chamber, $\delta J=-\eta\Delta\,c\,u^T$, one has
\begin{equation}
\delta u_{\mathrm{out}}^{\mathrm{GD}}
=-\eta\Delta\|u\|^2 c.
\label{eq:GD_output_shift}
\end{equation}
On the incoming active support $\mathsf{S}^-=(\ker J)^\perp$, the polar identity $J^+=(G^-)^{-1}J^T$ gives (writing $b:=J^T c$ for the pulled-back conjugate field, distinct from the blocking factor $b$ in $\mathscr{R}_b$)
\begin{equation}
\boxed{
\delta u_{W\to A}^{\min}
=-\eta\Delta\|u\|^2(G^-)^{-1}b,
\qquad b:=J^T c.
}
\label{eq:activity_riemannian_step}
\end{equation}
Equation~\eqref{eq:activity_riemannian_step} has the structure of a \emph{Riemannian / natural-gradient-like step in activity space with respect to the local pullback metric $G^-$}, conceptually distinct from parametric Fisher Natural Gradient \cite{Martens2015}. Its output effect matches the weight update exactly when $c\in\operatorname{Ran} J$, and in general reproduces its projected part $P_+ c$ (if $J$ is surjective, $P_+=\mathbb{I}$ and $\delta u_\perp$ vanishes identically even while $G^-$ continues to evolve).

\paragraph{Dynamical role of the orthogonal residual $\delta u_\perp$ and external target probes.}
The orthogonal decomposition
\begin{equation}
\delta u_{\mathrm{out}}
=P_+\delta u_{\mathrm{out}}+\delta u_\perp,
\qquad
P_+:=J J^+,
\label{eq:orthogonal_split_uout}
\end{equation}
separates the portion of the update emulable by an incoming activity shift from the component transverse to the current Jacobian image $\operatorname{Ran} J$. Under gradient descent,
\begin{equation}
\delta u_\perp
=-\eta\Delta\|u\|^2(\mathbb{I}-P_+)c
\label{eq:orthogonal_WA_residual_GD}
\end{equation}
quantifies the local closure defect of Weight--Activity duality on that probe.

On differentiable intervals where the rank of $J$ is locally constant, the Fr\'echet differential of the orthogonal projector $P_+=J J^+$ obeys the classical Golub--Pereyra identity \cite{GolubPereyra1973}:
\begin{equation}
\boxed{
\delta P_+
=(\mathbb{I}-P_+)\,\delta J\,J^+
+(J^+)^T\delta J^T(\mathbb{I}-P_+).
}
\label{eq:image_projector_variation}
\end{equation}
The transverse components $(\mathbb{I}-P_+)\delta J$ responsible for $\delta u_\perp$ are thus precisely the terms capable of rotating $\operatorname{Ran} J$. Note two operational points: first, in a multi-sample batch update, one sample's transverse contribution can partially cancel another's, so actual subspace rotation must be evaluated on the aggregated batch $\delta J$ at constant rank; second, at vanishing training residual ($\Delta=0$) the update $\delta u_\perp$ vanishes trivially even if the purely geometric defect $(\mathbb{I}-P_+)c$ remains nonzero.

Care is required in choosing which projector filters $c$ when testing support alignment. Because the Riesz-transported projector $P_r=U_r P_{r-1} U_r^T$ of Eq.~\eqref{eq:parallel_projector} already satisfies $\operatorname{Ran} P_r\subseteq\operatorname{Ran} J_r$ by polar construction, $(\mathbb{I}-P_+)P_r c=0$ holds identically even prior to training. A non-trivial probe of support learning therefore uses either the unrestricted defect $(\mathbb{I}-P_+)c$, or an \emph{external task-defined output projector} $Q_r$ on $V_r$ (specified independently of $\operatorname{Ran} J_r$, e.g., from downstream task directions before observing $\operatorname{Ran} J_r$):
\begin{enumerate}
    \item \emph{Transient support-rotation regime.} Whenever the task-filtered backward field has components outside the current Jacobian range,
    \begin{equation}
    (\mathbb{I}-P_+)Q_r c\neq 0,
    \label{eq:transient_transverse_forcing}
    \end{equation}
    this identifies a transverse component of the task-filtered field. Actual rotation of the Jacobian range is determined by Eq.~\eqref{eq:image_projector_variation} applied to the full update. When a synchronized operator $\widehat{\mathcal{A}}_{\mathcal{T}}$ possesses a critical spectral cluster isolated by a gap $\Delta_{\mathrm{gap}}>0$, the shift of its spectral projector under a perturbation $\delta\widehat{\mathcal{A}}_{\mathcal{T}}$ is controlled by the Davis--Kahan bound \cite{DavisKahan1970,Nordio2026N1}:
    \begin{equation}
    \|\delta P_{\mathcal{T}}\|
    \lesssim
    \frac{\|\delta\widehat{\mathcal{A}}_{\mathcal{T}}\|}{\Delta_{\mathrm{gap}}}.
    \label{eq:critical_projector_gap_control}
    \end{equation}

    \item \emph{Task-sector support-closure regime.} Once the transportable image aligns with the task-active error subspace, the task-filtered backward fields fall inside $\operatorname{Ran} J_r$:
    \begin{equation}
    Q_r c\in\operatorname{Ran} J_r,
    \qquad
    (\mathbb{I}-P_+)Q_r c\to 0.
    \label{eq:critical_WA_closure}
    \end{equation}
    When Eq.~\eqref{eq:critical_WA_closure} holds across a probe family spanning $\operatorname{Ran} Q_r$, it implies $\operatorname{Ran} Q_r\subseteq\operatorname{Ran} J_r$, allowing the external task sector $Q_r$ to coincide with an unmasked transported critical fiber $P_r$. Even after support closure, longitudinal metric strains, cross-Grams, and lifted holonomies may continue to evolve inside $\operatorname{Ran} J_r$ until the normalized beta function of $\widehat{\mathbf{C}}_{\mathcal{T}}$ vanishes.
\end{enumerate}

\section{Metric strain induced by Gradient Descent}
\label{sec:strain_metrico}

Even when $\operatorname{Ran} J$ remains fixed, equidistant inputs can be mapped to outputs at altered distances after a weight update. For a single mode or sample in a fixed chamber, the incoming self-Gram varies to first order as \cite{LePeraNordio2026P2,Nordio2026N1}
\begin{align}
\delta G^-
&=\delta J^T J+J^T\delta J+O(\eta^2)\nonumber\\
&=-\eta\Delta\bigl(u b^T+b u^T\bigr)+O(\eta^2).
\label{eq:weight_gram_strain}
\end{align}
This symmetric rank-two dipole is the elementary local source of target-induced metric deformation.

Dually, the variation of the local activity outer product $M^{\mathrm{act}}=u u^T$ induced by the minimal dual step~\eqref{eq:activity_riemannian_step} reads
\begin{equation}
\delta M^{\mathrm{act}}
=-\eta\Delta\|u\|^2
\Bigl[u b^T(G^-)^{-1}+(G^-)^{-1}b u^T\Bigr]+O(\eta^2).
\label{eq:activity_strain}
\end{equation}

An explicit $3\times 2$ example cleanly separates support tilt (Sec.~\ref{sec:wa_duality}) from internal metric strain, and can be realized inside an open bias-free ReLU chamber. Let $\{e_1,e_2,e_3\}$ be an orthonormal basis of $\mathbb{R}^3$ adapted to a two-dimensional plane such that $e_1$ has strictly positive coordinates in the neuron basis (e.g., $e_1=(1,1,1)^T/\sqrt{3}$), and let $J:\mathbb{R}^2\to\mathbb{R}^3$ be the $3\times 2$ matrix with columns $a e_1$ and $h e_2$ ($a,h>0$). For input $u=(1,0)^T$, the pre-activation $W u=a e_1$ has strictly positive entries in all three neurons, so $u$ lies inside an open bias-free ReLU chamber with $A=\mathbb{I}_3$, transportable plane $\operatorname{span}(e_1,e_2)$, and pullback metric $G^-=\operatorname{diag}(a^2,h^2)$. Under a small step $\delta J=-\epsilon c u^T$ ($\epsilon=\eta\Delta$):
\begin{itemize}
    \item If $c=e_3\perp\operatorname{Ran} J$, the first column becomes $a e_1-\epsilon e_3$: the transportable plane tilts in $\mathbb{R}^3$, whereas $G^-$ shifts to $\operatorname{diag}(a^2+\epsilon^2,h^2)$, with zero metric strain at first order $O(\epsilon)$.
    \item If $c=e_1\in\operatorname{Ran} J$, the first column becomes $(a-\epsilon)e_1$: the plane stays fixed while the first quadratic gain changes by $-2a\epsilon+O(\epsilon^2)$. Notice that WA transportability $(\mathbb{I}-P_+)c=0$ holds on this probe even when $a\neq h$.
\end{itemize}

Given a projector $P$ onto the critical sector, define the projected symmetric traceless extractor \cite{Nordio2026N1}:
\begin{equation}
\Pi_{P,0}(X)
:=P\operatorname{Sym}(X)P
-\frac{\operatorname{Tr}(P\operatorname{Sym}(X)P)}{\operatorname{Tr} P}\,P,
\label{eq:traceless_projector}
\end{equation}
and the anisotropic weight strain $\mathfrak{F}^-:=\Pi_{P,0}(\delta G^-)$. If $[G^-,P]=0$ and conformal neutrality holds on the critical support,
\begin{equation}
P G^- P=\tau P,
\label{eq:local_metric_neutrality_again}
\end{equation}
then the restricted inverse acts as $P(G^-)^{-1}P=\tau^{-1}P$, yielding exact traceless strain alignment:
\begin{equation}
\boxed{
\Pi_{P,0}(\delta M^{\mathrm{act}})
=\frac{\|u\|^2}{\tau}\,\mathfrak{F}^-.
}
\label{eq:strain_alignment}
\end{equation}
Conformal neutrality therefore does not annihilate the target-induced strain; rather, it makes its weight-space and activity-space representations proportional up to a positive scalar (in Sec.~\ref{subsec:wa_rigidity} we prove that requiring this proportionality universally across all probe pairs $(u,b)$ on a sector of dimension $\ge 2$ makes conformality both necessary and sufficient).

\section{Layer factorization and renormalization of the training coupling}
\label{sec:fattorizzazione_layer}

Consider first a single trajectory (or a subset of samples sharing a common activation chamber inside the block) and factorize a coarse block Jacobian into $K$ sublayers:
\begin{equation}
J=J_K J_{K-1}\cdots J_1.
\label{eq:block_factorization}
\end{equation}
Setting $J_{<m}:=J_{m-1}\cdots J_1$ and $J_{>m}:=J_K\cdots J_{m+1}$ (with empty products equal to the identity), if $u$ and $c$ denote the fields at the block boundaries, the incoming forward state and masked backward field governing $\delta W_m$ at internal cut $m$ are
\begin{equation}
u_{m-1}=J_{<m}u,
\qquad
c_m=A_m J_{>m}^T c.
\label{eq:internal_cut_fields}
\end{equation}
Since $A_m c_m=c_m$, updating each sublayer with learning rate $\eta_K$ gives
\begin{equation}
\delta W_m=-\eta_K\Delta\,c_m u_{m-1}^T,
\qquad
\delta J_m=A_m\delta W_m=-\eta_K\Delta\,c_m u_{m-1}^T.
\label{eq:sublayer_update}
\end{equation}
Applying the Leibniz product rule to $J^{(K)}=J_K\cdots J_1$,
\begin{equation}
\delta J^{(K)}
=\sum_{m=1}^K J_{>m}\delta J_m J_{<m}+O(\eta_K^2),
\label{eq:leibniz_expansion_single}
\end{equation}
and introducing the block-internal partial Grams
\begin{equation}
T_{m-1}:=J_{<m}^T J_{<m},
\qquad
\widetilde{\Sigma}_m:=J_{>m}A_m J_{>m}^T,
\label{eq:internal_partial_grams}
\end{equation}
we obtain the exact first-order identity:
\begin{equation}
\boxed{
\delta J^{(K)}
=-\eta_K\Delta
\sum_{m=1}^K
\widetilde{\Sigma}_m\,c\,u^T T_{m-1}.
}
\label{eq:refined_deltaJ}
\end{equation}
For unmasked linear chains, the appearance of a sum of left and right matrix-multiplication operators preconditioning the end-to-end gradient goes back to the analysis of deep linear networks by Arora, Cohen, and Hazan \cite{Arora2018}; here Eq.~\eqref{eq:refined_deltaJ} retains the internal ReLU mask $A_m$ and sets up the genuinely multi-sample double-masked kernel derived in Sec.~\ref{sec:multisample_refinement}.

\subsection{Local strain shape-invariance theorem}
\label{subsec:teorema_locale_strain}

Suppose that for each sublayer $m=1,\ldots,K$ there exist critical projectors $P_m$ satisfying
\begin{align}
P_m&=U_m P_{m-1} U_m^T,
\label{eq:cond_parallel}\\
[H_m,P_{m-1}]&=0,
\label{eq:cond_intertwining}\\
P_{m-1}H_m^2 P_{m-1}&=\tau_m P_{m-1},
\qquad \tau_m>0.
\label{eq:cond_conformal}
\end{align}
Setting $\tau:=\prod_{m=1}^K\tau_m$, the action of the internal partial Grams on the critical sector reduces by induction to pure scalars:
\begin{align}
P_0 T_{m-1} P_0&=\left(\prod_{\ell<m}\tau_\ell\right)P_0,
\label{eq:inductive_T}\\
P_K\widetilde{\Sigma}_m P_K&=\left(\prod_{\ell>m}\tau_\ell\right)P_K.
\label{eq:inductive_Sigma}
\end{align}
Notice that no extra factor from the mask $A_m$ appears in $P_K\widetilde{\Sigma}_m P_K$: Eq.~\eqref{eq:cond_parallel} implies $\operatorname{Ran} P_m\subseteq\operatorname{Ran} J_m\subseteq\operatorname{Ran} A_m$, hence $A_m P_m=P_m$. The mask acts as the identity on the single-trajectory critical fiber, while remaining crucial in cross-sample blocks.

Because upstream and downstream gains combine into the Dyson bottleneck factor \cite{LePeraNordio2026P2,Nordio2026N1}
\[
\left(\prod_{\ell<m}\tau_\ell\right)\left(\prod_{\ell>m}\tau_\ell\right)=\frac{\tau}{\tau_m},
\]
the projected anisotropic strain of the refined block factorizes as
\begin{equation}
\boxed{
\mathfrak{F}^{-(K)}
=\Lambda_K\,\mathfrak{F}^{-(1)},
\qquad
\Lambda_K
=\frac{\eta_K}{\eta}
\sum_{m=1}^K\frac{\tau}{\tau_m}.
}
\label{eq:local_strain_scaling}
\end{equation}
The same scaling holds for the outgoing strain $\mathfrak{F}^{+(K)}$. Conditions~\eqref{eq:cond_parallel}--\eqref{eq:cond_conformal} are sufficient for this shape invariance. Exact strain matching across resolutions ($\Lambda_K=1$) is achieved by renormalizing the training coupling according to
\begin{equation}
\boxed{
\eta_K
=\eta\left(\sum_{m=1}^K\frac{\tau}{\tau_m}\right)^{-1},
}
\label{eq:learning_rate_renormalization}
\end{equation}
which for homogeneous sublayers ($\tau_m=\tau^{1/K}$) takes the intensive form $\eta_K=(\eta/K)\tau^{1/K-1}$. The learning rate thus acts as a genuine \emph{running RG coupling} with respect to microscopic depth resolution.

\subsection{Multi-sample structure and direct emergence of the lifted channel}
\label{sec:multisample_refinement}

In the full multi-sample setting, different samples traverse distinct masks $A_m^\mu$ inside the same block ($J_m^\mu=A_m^\mu W_m$), whereas parameter updates are shared across all samples:
\begin{equation}
\delta W_m
=-\frac{\eta_K}{M}\sum_{\mu=1}^M
\Delta^\mu c_m^\mu (u_{m-1}^\mu)^T.
\label{eq:multisample_weight_update}
\end{equation}
Evaluating the variation along a probed trajectory $\lambda$, $\delta J_m^\lambda=A_m^\lambda\delta W_m$, with $u_{m-1}^\mu=J_{<m}^\mu u^\mu$ and $c_m^\mu=A_m^\mu(J_{>m}^\mu)^T c^\mu$, applying the Leibniz rule to $J^{\lambda,(K)}=J_K^\lambda\cdots J_1^\lambda$ yields to first order:
\begin{equation}
\boxed{
\begin{aligned}
\delta J^{\lambda,(K)}
&=-\frac{\eta_K}{M}\sum_{\mu=1}^M\Delta^\mu
\sum_{m=1}^K
\widetilde{\Sigma}_m^{\lambda\mu}\,c^\mu (u^\mu)^T T_{m-1}^{\mu\lambda}
+O(\eta_K^2),
\end{aligned}
}
\label{eq:multisample_refined_deltaJ}
\end{equation}
where the block-internal cross-Grams (acting on the fixed block-boundary spaces $V_{r-1}$ and $V_r$, independent of the internal index $m$) are
\begin{align}
T_{m-1}^{\mu\lambda}
&:=(J_{<m}^\mu)^T J_{<m}^\lambda\in\operatorname{End}(V_{r-1}),
\label{eq:internal_cross_T}
\\
\widetilde{\Sigma}_m^{\lambda\mu}
&:=J_{>m}^\lambda A_m^\lambda A_m^\mu (J_{>m}^\mu)^T\in\operatorname{End}(V_r).
\label{eq:internal_cross_Sigma}
\end{align}
Unlike single-sample or unmasked linear preconditioning \cite{Arora2018}, the appearance of the double co-activation mask $A_m^\lambda A_m^\mu$ for distinct samples $\lambda\neq\mu$ \cite{Nordio2026P1} is structural: setting $D_m^\mu:=A_m^\mu(J_{>m}^\mu)^T$ gives $\widetilde{\Sigma}_m^{\lambda\mu}=(D_m^\lambda)^T D_m^\mu$ and $\widetilde{\Sigma}_m^{\mu\lambda}=(\widetilde{\Sigma}_m^{\lambda\mu})^T$, making $\widetilde{\Sigma}_m^{\lambda\mu}$ a bona fide backward cross-Gram at the outgoing boundary of the block.

Applying row-vectorization $\operatorname{rvec}(A X B^T)=(A\otimes B)\operatorname{rvec}(X)$ and using $(T_{m-1}^{\mu\lambda})^T=T_{m-1}^{\lambda\mu}$, each summand in Eq.~\eqref{eq:multisample_refined_deltaJ} obeys
\begin{equation}
\boxed{
\operatorname{rvec}\!\left[
\widetilde{\Sigma}_m^{\lambda\mu} c^\mu (u^\mu)^T T_{m-1}^{\mu\lambda}
\right]
=
\left(
\widetilde{\Sigma}_m^{\lambda\mu}
\otimes
T_{m-1}^{\lambda\mu}
\right)
\operatorname{rvec}\!\left[c^\mu(u^\mu)^T\right].
}
\label{eq:multisample_vectorized_lifted}
\end{equation}
This defines on the block-boundary space $\mathbb{R}^M\otimes(V_r\otimes V_{r-1})$ the \emph{gradient lifted kernel}:
\begin{equation}
\boxed{
\mathcal{K}_m^{\lambda\mu}
:=\widetilde{\Sigma}_m^{\lambda\mu}
\otimes T_{m-1}^{\lambda\mu},
\qquad
\mathbf{K}_m:=\bigl[\mathcal{K}_m^{\lambda\mu}\bigr]_{\lambda,\mu=1}^M.
}
\label{eq:gradient_lifted_kernel}
\end{equation}
The cross-sample tensor geometry $\Sigma\otimes T$ is therefore not introduced ad hoc to build an RG scheme; it emerges directly from the Leibniz rule applied to shared-parameter gradient descent.

\subsection{Multi-sample metric strain and residual-weighted source closure}
\label{sec:multisample_metric_strain}

Passing from $\delta J^{\lambda,(K)}$ to the metric flow source, the first-order variation of the self-Gram $G^{-,\lambda}:=(J^\lambda)^T J^\lambda$ reads
\begin{equation}
\boxed{
\delta G^{-,\lambda,(K)}
=-\frac{\eta_K}{M}\sum_{\mu=1}^M\Delta^\mu
\sum_{m=1}^K
2\operatorname{Sym}\!\Bigl[
(J^\lambda)^T\widetilde{\Sigma}_m^{\lambda\mu}
 c^\mu(u^\mu)^T T_{m-1}^{\mu\lambda}
\Bigr]
+O(\eta_K^2).
}
\label{eq:multisample_Gram_strain}
\end{equation}
Prior to symmetrization, its vectorized form is
\begin{equation}
\boxed{
\operatorname{rvec}\!\left[
(J^\lambda)^T\widetilde{\Sigma}_m^{\lambda\mu}
 c^\mu(u^\mu)^T T_{m-1}^{\mu\lambda}
\right]
=
\bigl((J^\lambda)^T\otimes\mathbb{I}\bigr)
\mathcal{K}_m^{\lambda\mu}
\operatorname{rvec}\!\left[c^\mu(u^\mu)^T\right].
}
\label{eq:vectorized_strain_kernel_link}
\end{equation}
Because the prefactor $((J^\lambda)^T\otimes\mathbb{I})$, symmetrization $\operatorname{Sym}$, and subsequent congruence transport to the network endpoints are all independent of the internal index $m$, the entire resolution dependence resides in the sum of lifted kernels $\mathbf{K}_m$. Writing $J^\lambda=J_{>m}^\lambda J_m^\lambda J_{<m}^\lambda$ and $\Gamma_{>m}^\lambda:=(J_{>m}^\lambda)^T J_{>m}^\lambda\in\operatorname{End}(V_m)$, each term also admits the bilateral congruence representation along trajectory $\lambda$:
\begin{equation}
\boxed{
(J^\lambda)^T\widetilde{\Sigma}_m^{\lambda\mu}
 c^\mu(u^\mu)^T T_{m-1}^{\mu\lambda}
=
(J_{<m}^\lambda)^T
\Bigl[
(J_m^\lambda)^T\Gamma_{>m}^\lambda
A_m^\lambda c_m^\mu (u_{m-1}^\mu)^T
\Bigr]
J_{<m}^\lambda.
}
\label{eq:local_congruence_multisample_strain}
\end{equation}

Notice that summing Eq.~\eqref{eq:vectorized_strain_kernel_link} over $\mu$ applies $\mathbf{K}_m$ not to the bare dipole stack $\mathbf{d}_r:=\bigl[\operatorname{rvec}(c^\mu(u^\mu)^T)\bigr]_{\mu=1}^M$, but to the \emph{residual-weighted batch dipole}
\[
\mathbf{d}_{r,\Delta}
:=\bigl(\operatorname{diag}(\Delta^1,\ldots,\Delta^M)\otimes\mathbb{I}_{V_r\otimes V_{r-1}}\bigr)\mathbf{d}_r
=\bigl[\Delta^\mu\operatorname{rvec}(c^\mu(u^\mu)^T)\bigr]_{\mu=1}^M.
\]
Support closure of $\mathbf{d}_r$ alone does not imply closure of $\mathbf{d}_{r,\Delta}$ unless residual weighting preserves the target sector: already for $M=2$ scalar components, $\mathbf{d}_r=(1,1)^T$ lies on the symmetric line, whereas residuals $(\Delta^1,\Delta^2)=(1,-1)$ send $\mathbf{d}_{r,\Delta}=(1,-1)^T$ onto the orthogonal antisymmetric line. Assuming compatibility of the synchronized block-boundary projector $\mathbf{P}_{\mathcal{T}}$ with the subsequent $((J^\lambda)^T\otimes\mathbb{I})$ contraction, symmetrization, and endpoint congruence transport, an exact first-order sufficient \emph{source closure} condition is
\begin{equation}
\boxed{
(\mathbb{I}-\mathbf{P}_{\mathcal{T}})\mathbf{d}_{r,\Delta}=0,\qquad
\mathbf{P}_{\mathcal{T}}\mathbf{K}_{r,m}^{(K)}(\mathbb{I}-\mathbf{P}_{\mathcal{T}})=0,\qquad
(\mathbb{I}-\mathbf{P}_{\mathcal{T}})\mathbf{K}_{r,m}^{(K)}\mathbf{P}_{\mathcal{T}}=0
}
\label{eq:source_dipole_closure}
\end{equation}
(note that when $\mathbf{K}_{r,m}^{(K)}$ is strictly block-reducing, $\mathbf{P}_{\mathcal{T}}\mathbf{K}_{r,m}^{(K)}(\mathbb{I}-\mathbf{P}_{\mathcal{T}})=0$ already annihilates any orthogonal component $(\mathbb{I}-\mathbf{P}_{\mathcal{T}})\mathbf{d}_{r,\Delta}$ after final projection onto $\mathbf{P}_{\mathcal{T}}$; if Eq.~\eqref{eq:source_dipole_closure} holds only approximately up to norm $\varepsilon_{\mathrm{src}}$, the resulting source scaling acquires an explicit $O(\varepsilon_{\mathrm{src}})$ remainder). Violations of Eq.~\eqref{eq:source_dipole_closure} define \emph{source/lifted leakage} through which bulk dipoles feed into the target-active strain.

\section{From the local theorem to the lifted tensor: the role of cross-sample holonomies}
\label{sec:olonomie_cross_sample}

We now factorize coarse block $r$ sample by sample within the full network, $J_r^\mu=J_{r,K}^\mu\cdots J_{r,1}^\mu$. At internal cut $m\in\{1,\ldots,K\}$, define cumulative propagators to the network endpoints $V_0$ and $V_L$:
\begin{align}
F_{r,m-1}^\mu
&:=J_{r,m-1\leftarrow 1}^\mu F_{r-1}^\mu,
\label{eq:refined_endpoint_F}\\
B_{r,m}^\mu
&:=A_{r,m}^\mu (J_{r,K\leftarrow m+1}^\mu)^T B_r^\mu.
\label{eq:refined_endpoint_B}
\end{align}
By idempotence of the boundary mask $(A_{r,K}^\mu)^2=A_{r,K}^\mu$ (where $A_{r,K}^\mu$ coincides with the outgoing mask $A_r^\mu$ of coarse block $r$), the unrefined limit $K=1$ ($m=1$) identically recovers $B_{r,1}^\mu=B_r^\mu$. The lifted channel of sublayer $m$ lives directly on the fixed endpoint space $\mathscr{H}$ (independent of $m$):
\begin{equation}
\mathbf{C}_{r,m}^{(K)}
=\bigl[\mathcal{C}_{r,m}^{\mu\nu}\bigr]_{\mu,\nu=1}^M,
\qquad
\mathcal{C}_{r,m}^{\mu\nu}
=\Sigma_{r,m}^{\mu\nu}\otimes T_{r,m}^{\mu\nu},
\label{eq:internal_lifted_channel}
\end{equation}
with $T_{r,m}^{\mu\nu}=(F_{r,m-1}^\mu)^T F_{r,m-1}^\nu$ and $\Sigma_{r,m}^{\mu\nu}=(B_{r,m}^\mu)^T B_{r,m}^\nu$. Under this definition, $\Sigma_{r,m}^{\lambda\mu}$ and $T_{r,m}^{\lambda\mu}$ are the exact endpoint congruence transports of $\widetilde{\Sigma}_m^{\lambda\mu}$ and $T_{m-1}^{\lambda\mu}$, so $\mathbf{K}_m$ in Eq.~\eqref{eq:gradient_lifted_kernel} is the block-boundary representative of the same channel generating $\mathbf{C}_{r,m}^{(K)}$.

\subsection{Why local conformality does not trivialize the fixed point}
\label{subsec:conformalita_non_banalizza}

Suppose each sublayer is conformal on its own sample-wise critical sector:
\begin{equation}
J_{r,m}^\mu|_{E_{m-1}^\mu}
=\sqrt{\tau_{r,m}^\mu}\,
U_{r,m}^\mu|_{E_{m-1}^\mu}.
\label{eq:sample_conformal_transport}
\end{equation}
In diagonal blocks $\mu=\nu$, partial isometries $U^\mu$ cancel out of self-Grams, leaving pure scalar gains. In off-diagonal blocks $\mu\neq\nu$, however, relative forward and backward polar orientations and co-activations survive:
\begin{align}
Q_{F,m}^{\mu\nu}
&:=(U_{r,m-1\leftarrow 1}^\mu)^T
   U_{r,m-1\leftarrow 1}^\nu,
\label{eq:forward_relative_holonomy}
\\
Q_{B,m}^{\mu\nu}
&:=U_{r,K\leftarrow m+1}^\mu
   A_{r,m}^\mu A_{r,m}^\nu
   (U_{r,K\leftarrow m+1}^\nu)^T,
\label{eq:backward_relative_holonomy}
\end{align}
combining into the \emph{lifted relative holonomy}:
\begin{equation}
\mathcal{H}_m^{\mu\nu}
:=Q_{B,m}^{\mu\nu}\otimes Q_{F,m}^{\mu\nu}.
\label{eq:lifted_relative_holonomy}
\end{equation}
Because $\mathcal{H}_m^{\mu\nu}$ can remain highly structured even when all self-Grams are conformal, fixed-point anisotropy naturally resides in cross-sample relational geometry.

\subsection{Lifted coherence and direct invariance of the normalized block channel}
\label{subsec:coerenza_lifted}

\begin{quote}
\textbf{Definition (Block lifted coherence).}
\textit{A refined block is \emph{lifted-coherent} on the target-active sector if there exist positive scalars $a_{r,m}>0$ on $\mathscr{H}$ such that}
\begin{equation}
\boxed{
\mathbf{P}_{\mathcal{T}}\mathbf{C}_{r,m}^{(K)}\mathbf{P}_{\mathcal{T}}
=a_{r,m}\,
\mathbf{P}_{\mathcal{T}}\mathbf{C}_r^{(1)}\mathbf{P}_{\mathcal{T}}
\qquad \forall\,m=1,\ldots,K.
}
\label{eq:lifted_coherence}
\end{equation}
\end{quote}

Equation~\eqref{eq:lifted_coherence} is formulated explicitly as a \emph{sufficient} condition: weaker single-sample properties (conformal self-Grams, cross-sample flatness, and mask absorption) do not automatically produce a single sample-independent scalar $a_{r,m}$ across the entire multi-sample operator unless conformal gains are uniform across active samples ($\tau_{r,m}^\mu=\tau_{r,m}^\nu$), since global trace normalization does not remove relative sample-to-sample gain distortions.

\paragraph{Microscopic structure of lifted coherence.}
On the forward branch, Eq.~\eqref{eq:forward_relative_holonomy} obeys the exact recursion
\begin{equation}
Q_{F,m+1}^{\mu\nu}
=(U_{r,m-1\leftarrow 1}^{\mu})^T
\Bigl[(U_{r,m}^{\mu})^T U_{r,m}^{\nu}\Bigr]
U_{r,m-1\leftarrow 1}^{\nu}.
\label{eq:holonomy_forward_recursion}
\end{equation}
A sufficient condition preventing sublayer $m$ from generating new relative holonomy is \emph{local cross-sample flatness} of polar transport, expressed in incoming and outgoing typed forms:
\begin{align}
P_{r,m-1}^{\mu}
(U_{r,m}^{\mu})^T U_{r,m}^{\nu}
P_{r,m-1}^{\nu}
&\simeq
P_{r,m-1}^{\mu}P_{r,m-1}^{\nu},
\label{eq:sample_flat_polar_connection}
\\
P_{r,m}^{\mu}
U_{r,m}^{\mu}(U_{r,m}^{\nu})^T
P_{r,m}^{\nu}
&\simeq
P_{r,m}^{\mu}P_{r,m}^{\nu},
\label{eq:sample_flat_polar_connection_out}
\end{align}
which in a synchronized critical frame reduce symbolically to $(U_{r,m}^\mu)^T U_{r,m}^\nu\simeq\mathbb{I}_{\mathcal{T}}$ without requiring individual $U_{r,m}^\mu$ to be trivial.

On the backward branch, defining the co-activation projector $M_{r,m}^{\mu\nu}:=A_{r,m}^\mu A_{r,m}^\nu$, Eq.~\eqref{eq:backward_relative_holonomy} gives
\begin{equation}
Q_{B,m-1}^{\mu\nu}
=U_{r,K\leftarrow m+1}^{\mu}
U_{r,m}^{\mu}
M_{r,m-1}^{\mu\nu}
(U_{r,m}^{\nu})^T
(U_{r,K\leftarrow m+1}^{\nu})^T,
\label{eq:holonomy_backward_recursion}
\end{equation}
which is stationary under parallel co-activation transport:
\begin{equation}
U_{r,m}^{\mu}
M_{r,m-1}^{\mu\nu}
(U_{r,m}^{\nu})^T\big|_{\mathcal{T}}
\simeq
M_{r,m}^{\mu\nu}\big|_{\mathcal{T}}.
\label{eq:parallel_coactivation_transport}
\end{equation}

\paragraph{Mask absorption and gating leakage.}
Whenever each sample's critical fiber lies inside its active Jacobian range, $\operatorname{Ran} P_{r,m}^\mu\subseteq\operatorname{Ran} J_{r,m}^\mu\subseteq\operatorname{Ran} A_{r,m}^\mu$, mask absorption $A_{r,m}^\mu P_{r,m}^\mu=P_{r,m}^\mu=P_{r,m}^\mu A_{r,m}^\mu$ yields
\begin{equation}
\boxed{
P_{r,m}^{\mu}M_{r,m}^{\mu\nu}P_{r,m}^{\nu}
=P_{r,m}^{\mu}P_{r,m}^{\nu},
}
\label{eq:projected_coactivation_overlap}
\end{equation}
and transporting from cut $m-1$ to cut $m$ gives
\begin{equation}
\boxed{
U_{r,m}^{\mu}
\bigl(P_{r,m-1}^{\mu}M_{r,m-1}^{\mu\nu}P_{r,m-1}^{\nu}\bigr)
(U_{r,m}^{\nu})^T
=
P_{r,m}^{\mu}
\bigl[U_{r,m}^{\mu}(U_{r,m}^{\nu})^T\bigr]
P_{r,m}^{\nu}.
}
\label{eq:transported_coactivation_overlap}
\end{equation}
Thus, in the absence of mask truncation, outgoing cross-sample flatness~\eqref{eq:sample_flat_polar_connection_out} automatically implies the projected version of Eq.~\eqref{eq:parallel_coactivation_transport}. An independent obstruction arises when a shared critical projector $P_{r,m}$ spills outside the active ReLU chamber of sample $\mu$, defining the \emph{gating leakage} defect:
\begin{equation}
\mathcal{L}_{r,m}^{\mu}
:=(\mathbb{I}-A_{r,m}^{\mu})P_{r,m},
\qquad
\ell_{r,m}^{\mu}:=\|\mathcal{L}_{r,m}^{\mu}\|.
\label{eq:gating_leakage_defect}
\end{equation}
When these defects vanish, $Q_{F,m+1}^{\mu\nu}\simeq Q_{F,m}^{\mu\nu}$ and $Q_{B,m-1}^{\mu\nu}\simeq Q_{B,m}^{\mu\nu}$, keeping the shape of $\mathcal{H}_m^{\mu\nu}$ covariantly stationary across internal cuts up to conformal gains.

At the level of the synchronized gradient kernel $\mathbf{K}_{r,m}^{(K)}$, if gradient-kernel lifted coherence holds (a condition distinct from channel coherence~\eqref{eq:lifted_coherence}),
\begin{equation}
\boxed{
\mathbf{P}_{\mathcal{T}}\mathbf{K}_{r,m}^{(K)}\mathbf{P}_{\mathcal{T}}
=a_{r,m}^{\mathrm{grad}}\,
\mathbf{P}_{\mathcal{T}}\mathbf{K}_r^{(1)}\mathbf{P}_{\mathcal{T}},
}
\label{eq:gradient_lifted_coherence}
\end{equation}
together with exact source closure~\eqref{eq:source_dipole_closure} and projection-transport compatibility, linearity of Eq.~\eqref{eq:vectorized_strain_kernel_link} implies at first order for the multi-sample block source:
\begin{equation}
\boxed{
\mathbf{S}_r^{(K)}
=\Lambda_{r,K}^{\mathrm{MS}}\mathbf{S}_r^{(1)},
\qquad
\Lambda_{r,K}^{\mathrm{MS}}
:=\frac{\eta_K}{\eta}
\sum_{m=1}^K a_{r,m}^{\mathrm{grad}}
}
\label{eq:multisample_source_scaling}
\end{equation}
(plus $O(\varepsilon_{\mathrm{src}})$ if source closure is only approximate). In the \emph{gain-only} regime (stationary holonomies and sample-independent conformal gains across $\mathcal{T}$), one recovers $a_{r,m}^{\mathrm{grad}}=\tau_r/\tau_{r,m}$ and $\Lambda_{r,K}^{\mathrm{MS}}=\Lambda_{r,K}$.

For a single aggregated block channel $\mathbf{C}_{r,\mathrm{block}}^{(K)}:=\sum_{m=1}^K\omega_m\mathbf{C}_{r,m}^{(K)}$ ($\omega_m>0$), lifted coherence~\eqref{eq:lifted_coherence} gives $\mathbf{P}_{\mathcal{T}}\mathbf{C}_{r,\mathrm{block}}^{(K)}\mathbf{P}_{\mathcal{T}}=(\sum_m\omega_m a_{r,m})\mathbf{P}_{\mathcal{T}}\mathbf{C}_r^{(1)}\mathbf{P}_{\mathcal{T}}$ and hence direct single-block invariance after trace normalization:
\begin{equation}
\boxed{
\widehat{\mathbf{C}}_{r,\mathcal{T}}^{(K)}
=\widehat{\mathbf{C}}_{r,\mathcal{T}}^{(1)}.
}
\label{eq:block_channel_invariance}
\end{equation}

\paragraph{Dynamically canonical block weights, depth measure, and global block-sum proportionality.}
Contracting with endpoint probes $\zeta^\mu:=b_L^\mu\otimes u_0^\mu$ ($K_{r,m}^{\mu\nu}=(\zeta^\mu)^T\mathcal{C}_{r,m}^{\mu\nu}\zeta^\nu$), the first-order functional output shift produced by the block updated at step size $\eta_K$ is
\begin{equation}
\delta f_r^{\mu,(K)}
=-\frac{\eta}{M}\sum_{\nu=1}^M\Delta^\nu
(\zeta^\mu)^T
\left[
\frac{\eta_K}{\eta}\sum_{m=1}^K
\mathcal{C}_{r,m}^{\mu\nu}
\right]
\zeta^\nu,
\label{eq:functional_block_response}
\end{equation}
selecting for scalar gradient descent the canonical dynamical weights
\begin{equation}
\boxed{
\omega_m^{\mathrm{dyn}}=\frac{\eta_K}{\eta}
}
\label{eq:canonical_block_weights}
\end{equation}
(generalizing to $\omega_m^{\mathrm{dyn}}=\eta_{K,m}/\eta$, whereas preconditioned optimizers induce operator-valued weights). In the global depth sum~\eqref{eq:global_lifted_operator}, subdividing coarse block $r$ comes with a depth-measure constraint
\begin{equation}
\boxed{
\sum_{m\in r}w_{r,m}^{\mathrm{depth}}=w_r^{\mathrm{coarse}}.
}
\label{eq:depth_measure_renormalization}
\end{equation}
Crucially, however, bare additivity of the depth measure~\eqref{eq:depth_measure_renormalization} alone does \emph{not} suffice to preserve the multi-block normalized state $\widehat{\mathbf{C}}_{\mathcal{T}}$ when the coherence factors $a_{r,m}$ vary across blocks $r$. Let $B_r:=\mathbf{P}_{\mathcal{T}}\mathbf{C}_r^{(1)}\mathbf{P}_{\mathcal{T}}$ denote the coarse target channel of block $r$, and let $w_{r,m}>0$ be the actual weights applied in the refined global sum (incorporating any dynamical factors according to the chosen convention). Under Eq.~\eqref{eq:lifted_coherence}, the refined and coarse global sums compare as
\[
\mathbf{C}_{\mathcal{T}}^{\mathrm{fine}}=\sum_{r=1}^L q_r B_r,
\qquad
q_r:=\sum_{m=1}^K w_{r,m}a_{r,m},
\qquad
\mathbf{C}_{\mathcal{T}}^{\mathrm{coarse}}=\sum_{r=1}^L w_r^{\mathrm{coarse}} B_r.
\]
For example, if $L=2$ with two orthogonal rank-one blocks $B_1=e_1 e_1^T$, $B_2=e_2 e_2^T$ and equal coarse weights $w_1^{\mathrm{coarse}}=w_2^{\mathrm{coarse}}=1/2$, doubling the effective multiplier on the first block ($q_1=1, q_2=1/2$) leaves each individual normalized block $\widehat{\mathbf{C}}_{r,\mathcal{T}}$ invariant yet shifts the global normalized state from $\mathbb{I}_2/2$ to $\operatorname{diag}(2/3,1/3)$! Preserving the global normalized state $\widehat{\mathbf{C}}_{\mathcal{T}}$ across resolutions therefore requires $\mathbf{C}_{\mathcal{T}}^{\mathrm{fine}}\propto\mathbf{C}_{\mathcal{T}}^{\mathrm{coarse}}$, for which a clean sufficient condition is uniform block-weight proportionality:
\[
q_r=\sum_{m=1}^K w_{r,m}a_{r,m}=c\,w_r^{\mathrm{coarse}}
\qquad \forall\,r=1,\ldots,L\quad (c>0).
\]

\section{Tensorial beta function, coupling renormalization, and anisotropic fixed point}
\label{sec:beta_e_punto_fisso}

Writing the unnormalized depth-profile flow on the target-active sector as $\partial_s\mathbf{C}_{\mathcal{T}}=\Gamma(s)\mathbf{C}_{\mathcal{T}}+\mathbf{S}_{\mathcal{T}}$ \cite{Nordio2026N1}, at fixed projector $\mathbf{P}_{\mathcal{T}}$ the normalized profile beta function reads
\begin{equation}
\boxed{
\boldsymbol{\beta}_{\mathcal{T}}
=s\left[
\frac{\mathbf{S}_{\mathcal{T}}}{Z}
-\widehat{\mathbf{C}}_{\mathcal{T}}
\operatorname{Tr}\!\left(\frac{\mathbf{S}_{\mathcal{T}}}{Z}\right)
\right],
}
\label{eq:normalized_beta}
\end{equation}
where the common dilation rate $\Gamma(s)$ cancels out. Full tensorial stationarity requires complete operatorial vanishing,
\begin{equation}
\boxed{
\boldsymbol{\beta}_{\mathcal{T}}[\widehat{\mathbf{C}}_{\mathcal{T},\star}]=0
\quad\Longleftrightarrow\quad
\mathbf{S}_{\mathcal{T},\star}=\gamma_\star\mathbf{C}_{\mathcal{T},\star}
}
\label{eq:tensorial_beta_zero}
\end{equation}
for some scalar $\gamma_\star$, ruling out persistent isospectral rotations of eigenspaces as well \cite{Nordio2026N1}.

\subsection{Matching both channel sums and source sums across blocks}
\label{subsec:conseguenze_fattorizzazione}

Exactly the same multi-block weighting issue applies to both channels and sources: since $\mathbf{S}_r^{(K)}=\Lambda_{r,K}^{\mathrm{MS}}\mathbf{S}_r^{(1)}$ block by block, block-dependent multipliers $\Lambda_{r,K}^{\mathrm{MS}}$ can deform the global source sum $\sum_r\Lambda_{r,K}^{\mathrm{MS}}\mathbf{S}_r^{(1)}$ relative to $\sum_r\mathbf{S}_r^{(1)}$, just as non-proportional $q_r$ can deform $\mathbf{C}_{\mathcal{T}}^{\mathrm{fine}}$. A sufficient way to preserve both properties is to match the block multipliers uniformly: (i) $q_r=c\,w_r^{\mathrm{coarse}}$ with a common $c>0$ for the global channel sum, and (ii) $\Lambda_{r,K}^{\mathrm{MS}}=\Lambda_K^{\mathrm{MS}}$ independent of $r$ (for instance $\Lambda_{r,K}^{\mathrm{MS}}=1$ via blockwise learning-rate renormalization, recovering Eq.~\eqref{eq:learning_rate_renormalization} in the gain-only regime, where $w_{r,m}=w_r^{\mathrm{coarse}}\omega_m^{\mathrm{dyn}}$ also gives $q_r=\Lambda_{r,K}^{\mathrm{MS}}w_r^{\mathrm{coarse}}=w_r^{\mathrm{coarse}}$ automatically).

\subsection{Sufficient proposition for invariance under the specified depth blocking}
\label{subsec:proposizione_stabilita}

\begin{quote}
\textbf{Proposition (Sufficient conditions for invariance under the specified depth blocking).}
\textit{Suppose that, on a target-active cluster isolated by a spectral gap $\Delta_{\mathrm{gap}}>0$, the following exact first-order conditions hold:}
\begin{enumerate}
    \item \textit{critical projectors are parallel transported across cuts;}
    \item \textit{positive polar moduli intertwine the critical bundle and act conformally on it;}
    \item \textit{cross-sample channels satisfy block lifted coherence~\eqref{eq:lifted_coherence} and synchronized gradient kernels satisfy gradient lifted coherence~\eqref{eq:gradient_lifted_coherence} (microscopically realizable via covariant cross-sample flatness, sample-uniform gains, and mask absorption at zero gating leakage);}
    \item \textit{residual-weighted source dipoles and off-diagonal kernel blocks satisfy exact source closure~\eqref{eq:source_dipole_closure}, with projections compatible with endpoint congruence transport;}
    \item \textit{training couplings are renormalized so that $\Lambda_{r,K}^{\mathrm{MS}}=1$ for every block $r$ (or a common $r$-independent scalar $\Lambda_K^{\mathrm{MS}}$);}
    \item \textit{in the global depth sum, refined block weights satisfy $q_r=\sum_{m=1}^K w_{r,m}a_{r,m}=c\,w_r^{\mathrm{coarse}}$ with a block-independent constant $c>0$ (or direct proportionality $\mathbf{C}_{\mathcal{T}}^{\mathrm{fine}}\propto\mathbf{C}_{\mathcal{T}}^{\mathrm{coarse}}$, together with coherent profile conditions for $\mathbf{S}_{\mathcal{T}}$).}
\end{enumerate}
\textit{Then the specified depth blocking preserves both the normalized tensor $\widehat{\mathbf{C}}_{\mathcal{T}}$ and, when present along the profile, the first-order tensorial stationarity condition $\boldsymbol{\beta}_{\mathcal{T}}=0$. Whenever the invariant state is not proportional to $\mathbf{P}_{\mathcal{T}}$, it forms a non-trivial anisotropic fixed point of the specified blocking.}
\end{quote}

\section{Coarse-graining, semigroup irreversibility, and effective critical-sector reversibility}
\label{sec:semigruppo_reversibilita}

Globally, coarse-graining along a ReLU network typically acts as an irreversible semigroup owing to null-space projections in the bulk and trace quotienting. Yet in a common parallel frame on the critical fiber $E_0$, synchronized conformal transport acts as $\overline{J}_r|_{E_0}=\sqrt{\tau_r}\,\mathbb{I}_{E_0}$ \cite{Nordio2026N1}, so for every symmetric traceless tensor $X\in\operatorname{Sym}_0(E_0)$ the normalized local transport map
\begin{equation}
\mathscr{T}_r[X]:=\tau_r^{-1}\overline{J}_r X\overline{J}_r^T=X
\label{eq:effective_reversible_transport}
\end{equation}
coincides with the identity and is effectively invertible on the restricted critical subspace:
\begin{equation}
\boxed{
\begin{gathered}
\text{Globally irreversible RG semigroup on the bulk}\\
+\;\text{neutral reversible transport on the synchronized critical bundle.}
\end{gathered}
}
\label{eq:semigroup_dichotomy}
\end{equation}

\section{Local target-metric fidelity and conformal rigidity from Weight--Activity closure}
\label{sec:generalizzazione_rigidita_wa}

As formulated in Ref.~\cite{Nordio2026N1}, given a differentiable target relation $f_\star:\mathcal{M}\to\mathcal{Y}$ with locally Lipschitz tangent map $\mathcal{J}_\star(z)=Df_\star(z)$ and target-induced metric $g_{\mathcal{T}}(z)=\mathcal{J}_\star(z)^T\mathcal{J}_\star(z)$ on the active tangent space $E_{\mathcal{T}}=(\ker\mathcal{J}_\star)^\perp$, faithful local preservation of task similarity structure by the learned map $f$ (with active pullback metric $g_{\mathrm{L}}(z)=(\mathcal{J}|_{E_{\mathcal{T}}})^T(\mathcal{J}|_{E_{\mathcal{T}}})$) reads intrinsically
\begin{equation}
\boxed{
g_{\mathrm{L}}=\tau_{\mathcal{T}} g_{\mathcal{T}}
\qquad \text{on }E_{\mathcal{T}},
}
\label{eq:intrinsic_target_conformality}
\end{equation}
without requiring preliminary coordinate whitening. Connecting this local target-metric fidelity to out-of-sample generalization error is a physical thesis to be tested on held-out probes.

\subsection{Conformal rigidity from Weight--Activity closure}
\label{subsec:wa_rigidity}

We now establish the microscopic link between WA duality and Eq.~\eqref{eq:intrinsic_target_conformality} by separating transverse kinematic closure, metric conformal rigidity, and boundary target anchoring.

\paragraph{Transverse closure on an external task projector.}
Let $Q_r$ be an orthogonal projector onto a task-defined output subspace of $V_r$ (specified independently of $\operatorname{Ran} J_r$), and set $P_{r,+}:=J_r J_r^+$ (on a shared image such as a common chamber, or fiber-by-fiber with $J_r^\mu$ and $P_{r,+}^\mu$ once fiber identifications are fixed). Assume \emph{backward richness} of the explored task-filtered backward fields:
\begin{equation}
\operatorname{span}\{Q_r c_r^\mu\}_{\mu\in\mathcal{I}}=\operatorname{Ran} Q_r.
\label{eq:backward_richness}
\end{equation}
If WA duality is kinematically closed on $\operatorname{Ran} Q_r$ for every $\mu\in\mathcal{I}$, $(\mathbb{I}-P_{r,+})Q_r c_r^\mu=0$, linearity immediately implies
\begin{equation}
\boxed{
\operatorname{Ran} Q_r\subseteq\operatorname{Ran} J_r\subseteq\operatorname{Ran} A_r,
\qquad
(\mathbb{I}-A_r)Q_r=0,
}
\label{eq:WA_support_gating_closure}
\end{equation}
eliminating ReLU gating leakage on $\operatorname{Ran} Q_r$ (and allowing $Q_r$ to align with a transported critical projector $P_r$). Moreover, for the task-filtered update $\delta J_{r,Q}:=-\eta\sum_{\mu\in\mathcal{I}}\Delta^\mu(Q_r c_r^\mu)(u_{r-1}^\mu)^T$, one has $(\mathbb{I}-P_{r,+})\delta J_{r,Q}=0$, so transverse forcing on the range projector vanishes at constant rank:
\begin{equation}
\mathrm{D}P_{r,+}[\delta J_{r,Q}]=0
\label{eq:critical_no_transverse_projector_forcing}
\end{equation}
(whereas bulk components $(\mathbb{I}-Q_r)c_r^\mu$ can still perturb $P_{r,+}$, keeping parallel transport of $P_r$ a distinct spectral-geometric condition).

\paragraph{WA conformal rigidity lemma.}
Let $E=\operatorname{Ran} P$ be a reducing subspace for $G^-=J^T J$ with $\dim E\ge 2$ and $G^-|_E\succ 0$, and set $Q:=P(G^-|_E)^{-1}P$. Stripping common scalar prefactors from the gradient-descent step, define the two \emph{strain maps} (note that the factor $\|u\|^2$ makes $\mathcal{A}_Q$ cubic in $u$ and linear in $b$):
\begin{align}
\mathcal{W}(u,b)&:=u b^T+b u^T,
\label{eq:W_strain_form}\\
\mathcal{A}_Q(u,b)&:=\|u\|^2\bigl(u b^T Q+Q b u^T\bigr),
\qquad u,b\in E.
\label{eq:A_strain_form}
\end{align}

\begin{quote}
\textbf{Lemma (WA conformal rigidity).}
\textit{Universal traceless strain alignment,}
\begin{equation}
\Pi_{P,0}\!\left(\mathcal{A}_Q(u,b)\right)
=\alpha(u)\,\Pi_{P,0}\!\left(\mathcal{W}(u,b)\right)
\qquad \forall\,u\in E\setminus\{0\},\; b\in E,
\label{eq:WA_metric_exactness_universal}
\end{equation}
\textit{with a scalar $\alpha(u)>0$ independent of $b$, holds \emph{if and only if} there exists $\tau>0$ such that}
\begin{equation}
\boxed{
P G^- P=\tau P,
}
\label{eq:WA_conformal_rigidity}
\end{equation}
\textit{in which case $\alpha(u)=\|u\|^2/\tau$. (For $\dim E=1$, $\Pi_{P,0}\equiv 0$ identically and the traceless comparison has no discriminating power.)}
\end{quote}

\textit{Proof.}
If Eq.~\eqref{eq:WA_conformal_rigidity} holds, then $Q=\tau^{-1}P$ on $E$ and Eq.~\eqref{eq:WA_metric_exactness_universal} follows immediately with $\alpha(u)=\|u\|^2/\tau$. Conversely, choose an orthonormal eigenbasis $\{e_i\}$ of $E$ with $Q e_i=\lambda_i e_i$. With $u=e_i$ ($\|e_i\|^2=1$) and $b=e_i$, the nonzero traceless diagonal part $\Pi_{P,0}\mathcal{W}(e_i,e_i)=2(e_i e_i^T-P/\dim E)\neq 0$ (since $\dim E\ge 2$) versus $\Pi_{P,0}\mathcal{A}_Q(e_i,e_i)=2\lambda_i(e_i e_i^T-P/\dim E)$ forces $\alpha(e_i)=\lambda_i$. Keeping $u=e_i$ and taking $b=e_j$ for any $j\neq i$, the off-diagonal traceless part $\Pi_{P,0}\mathcal{W}(e_i,e_j)=e_i e_j^T+e_j e_i^T$ versus $\Pi_{P,0}\mathcal{A}_Q(e_i,e_j)=\lambda_j(e_i e_j^T+e_j e_i^T)$ forces $\alpha(e_i)=\lambda_j$. Thus $\lambda_j=\lambda_i$ for all $i,j$, so $Q$ is scalar on $E$, proving Eq.~\eqref{eq:WA_conformal_rigidity}. $\square$

\paragraph{Covariant form, boundary target anchoring, and role of the RG fixed point.}
Endowing the critical fibers $E_{r-1}$ and $E_r$ with positive definite intrinsic metrics $h_{r-1},h_r$ and formulating WA duality with respect to the induced inner products via $\widetilde{J}_r:=h_r^{1/2}J_r h_{r-1}^{-1/2}$, the Lemma implies $\widetilde{J}_r^T\widetilde{J}_r=\tau_r\mathbb{I}_{E_{r-1}}$, or in intrinsic covariant form:
\begin{equation}
\boxed{
J_r^T h_r J_r=\tau_r h_{r-1}
\qquad\text{on }E_{r-1}.
}
\label{eq:covariant_WA_conformal_transport}
\end{equation}
Composing across layers for $F_L=J_L\cdots J_1$ gives $F_L^T h_L F_L=(\prod_{r=1}^L\tau_r)h_0$ on $E_0$. Imposing at this stage the boundary conditions of \emph{target anchoring},
\begin{equation}
E_0=E_{\mathcal{T}},
\qquad
h_0=g_{\mathcal{T}},
\qquad
h_L=\mathbb{I}_{\mathcal{Y}}\big|_{E_L},
\label{eq:target_metric_anchoring}
\end{equation}
directly yields the local target-metric fidelity corollary:
\begin{equation}
\boxed{
g_{\mathrm{L}}=F_L^T F_L
=\tau_{\mathcal{T}} g_{\mathcal{T}}
\quad\text{on }E_{\mathcal{T}},
\qquad
\tau_{\mathcal{T}}:=\prod_{r=1}^L\tau_r.
}
\label{eq:WA_target_metric_corollary}
\end{equation}
Target anchoring selects \emph{which} geometry is preserved from the boundary, whereas $\mathscr{R}_b[\widehat{\mathbf{C}}_{\mathcal{T}}]=\widehat{\mathbf{C}}_{\mathcal{T}}$ (and profile stationarity $\boldsymbol{\beta}_{\mathcal{T}}=0$, which coincides with RG scale invariance only under an additional self-similarity relation) governs persistence across scales:
\begin{equation}
\boxed{
\begin{aligned}
&\text{transverse WA closure on }Q_r\text{ + backward richness}
\;\Longrightarrow\;\operatorname{Ran} Q_r\subseteq\operatorname{Ran} J_r\text{ and zero gating leakage,}\\
&\text{universal WA strain-map alignment}
\;\Longleftrightarrow\;\text{covariant conformal rigidity on the critical bundle,}\\
&\text{boundary target anchoring}\;\Longrightarrow\;g_{\mathrm{L}}=\tau_{\mathcal{T}} g_{\mathcal{T}}\;\text{(faithful local preservation of }g_{\mathcal{T}}\text{)},\\
&\mathscr{R}_b[\widehat{\mathbf{C}}_{\mathcal{T}}]=\widehat{\mathbf{C}}_{\mathcal{T}}\;\;(\text{and }\boldsymbol{\beta}_{\mathcal{T}}=0)\;\Longrightarrow\;\text{invariance under specified blocking / cut stationarity.}
\end{aligned}
}
\label{eq:WA_fixedpoint_logic}
\end{equation}

\section{Physical interpretation: symmetry breaking and stabilization of learned geometry}
\label{sec:interpretazione_fisica}

A locally conformal background $P G^- P=\tau P$ corresponds to the trivial branch only when the full normalized lifted operator remains uniform, $\widehat{\mathbf{C}}_{\mathcal{T},0}=\mathbf{P}_{\mathcal{T}}/d_{\mathcal{T}}$. Writing $\widehat{\mathbf{C}}_{\mathcal{T}}=\mathbf{P}_{\mathcal{T}}/d_{\mathcal{T}}+X$ with $\operatorname{Tr} X=0$, a geometric transition \cite{LePeraNordio2026P2,Nordio2026N1} corresponds to departure from $X=0$ toward an ordered state $\widehat{\mathbf{C}}_{\mathcal{T},\star}=\mathbf{P}_{\mathcal{T}}/d_{\mathcal{T}}+X_\star$ ($X_\star\neq 0$) satisfying $\mathscr{R}_b[\widehat{\mathbf{C}}_{\mathcal{T},\star}]=\widehat{\mathbf{C}}_{\mathcal{T},\star}$ under the specified blocking. There is no contradiction between non-zero relational anisotropy $X_\star$ (carried by cross-sample holonomies and target-anchored metrics) and local conformal neutrality along the critical bundle:
\begin{center}
\fbox{\parbox{0.88\textwidth}{\centering\small
\textit{Symmetry breaking generates the learned geometry. Conformal rigidity preserves local shape on the critical bundle. Global invariance under depth blocking also depends on cross-sample coherence and block weighting.}
}}
\end{center}

\section{Logical status of results: what is proved and what remains conjectural}
\label{sec:statuto_logico}

To summarize the deductive structure of the paper and cleanly separate exact local theorems from the global dynamical conjecture, Table~\ref{tab:logical_status} records the logical status and domain of validity of each statement.

\begin{table}[htbp]
\centering
\small
\begin{tabular}{@{}p{4.5cm}p{2.9cm}p{7.5cm}@{}}
\toprule
\textbf{Statement / Result} & \textbf{Logical status} & \textbf{Validity assumptions and structural scope} \\
\midrule
Minimal Activity$\to$Weight solution, Eq.~\eqref{eq:AtoW_minimal} & Exact identity & $u\neq 0$, first-order local kinematics \\
\addlinespace
Weight$\to$Activity pseudoinverse, Eq.~\eqref{eq:WtoA_projection} & Exact identity & Full exactness iff $\delta u_{\mathrm{out}}\in\operatorname{Ran} J$; otherwise least-squares projection \\
\addlinespace
Residual $\delta u_\perp$ and variation $\delta P_+$, Eqs.~\eqref{eq:orthogonal_WA_residual_GD}--\eqref{eq:image_projector_variation} & Exact at first order & Locally constant rank of $J$ \cite{GolubPereyra1973}; actual subspace tilt uses aggregated batch $\delta J$ \\
\addlinespace
Local Gram strain, Eq.~\eqref{eq:weight_gram_strain} & Exact at first order & Fixed ReLU activation chamber \\
\addlinespace
Weight/activity strain alignment, Eq.~\eqref{eq:strain_alignment} & Sufficient condition & Polar intertwining and conformal neutrality on the support \\
\addlinespace
Strain scaling under $1\to K$ refinement, Eq.~\eqref{eq:local_strain_scaling} & Sufficient, 1st order & Single trajectory or common chamber; requires running coupling~\eqref{eq:learning_rate_renormalization} for $\Lambda_K=1$ \\
\addlinespace
Multi-sample lifted kernel $\mathbf{K}_m$, Eq.~\eqref{eq:gradient_lifted_kernel} & Exact at first order & Shared weights and sample-dependent double mask $A_m^\lambda A_m^\mu$ \\
\addlinespace
Multi-sample metric strain, Eq.~\eqref{eq:multisample_Gram_strain} & Exact at first order & Bilateral congruence via $\Gamma_{>m}^\lambda$ along the evaluated trajectory \\
\addlinespace
Mask absorption in co-activation, Eq.~\eqref{eq:projected_coactivation_overlap} & Exact on support & Requires $\operatorname{Ran} P_{r,m}^\mu\subseteq\operatorname{Ran} A_{r,m}^\mu$; violation defines gating leakage $\mathcal{L}_{r,m}^\mu$ \\
\addlinespace
Multi-sample source scaling, Eq.~\eqref{eq:multisample_source_scaling} & Sufficient, 1st order & Exact gradient lifted coherence~\eqref{eq:gradient_lifted_coherence} + weighted source closure~\eqref{eq:source_dipole_closure} + transport compatibility \\
\addlinespace
Invariance of $\widehat{\mathbf{C}}_{r,\mathcal{T}}^{(K)}$ and global $\widehat{\mathbf{C}}_{\mathcal{T}}$, Eq.~\eqref{eq:block_channel_invariance} & Exact given hypotheses & Single block via Eq.~\eqref{eq:lifted_coherence}; global invariance is guaranteed if $q_r=\sum_m w_{r,m}a_{r,m}=c\,w_r^{\mathrm{coarse}}$ \\
\addlinespace
Canonical dynamical weights $\omega_m^{\mathrm{dyn}}$, Eq.~\eqref{eq:canonical_block_weights} & Exact for scalar GD & Preconditioned optimizers induce operator-valued effective weights \\
\addlinespace
Transverse WA closure on $Q_r$, Eqs.~\eqref{eq:backward_richness}--\eqref{eq:WA_support_gating_closure} & Exact implication & External task projector $Q_r$ + backward richness; eliminates gating leakage on $\operatorname{Ran} Q_r$ \\
\addlinespace
WA conformal rigidity lemma, Eq.~\eqref{eq:WA_conformal_rigidity} & Necessary and sufficient & Reducing subspace $E$ with $\dim E\ge 2$; universal alignment $\forall\,u\in E\setminus\{0\},b\in E$ \\
\addlinespace
Target-metric fidelity corollary, Eq.~\eqref{eq:WA_target_metric_corollary} & Conditional exact & Requires covariant conformal transport~\eqref{eq:covariant_WA_conformal_transport} and boundary target anchoring~\eqref{eq:target_metric_anchoring} \\
\addlinespace
Convergence of GD to anisotropic fixed point & Dynamical conjecture & Requires statistical/DMFT closure and numerical protocols of Sec.~\ref{sec:direzioni_numeriche} \\
\bottomrule
\end{tabular}
\caption{Summary of logical status: separation between exact kinematic identities, conditional/rigidity theorems, and global dynamical conjectures.}
\label{tab:logical_status}
\end{table}

\section{Literature positioning and originality of results}
\label{sec:literature_positioning}

Weight--Activity duality, gradient preconditioning in deep factorizations, pullback metrics, criticality, and RG analogies each have substantial precedents. Within this landscape, our specific contribution---in continuity with Refs.~\cite{Nordio2026P1,LePeraNordio2026P2,Nordio2026N1}---centers on the double-masked cross-sample gradient kernel for distinct samples, the necessary and sufficient WA conformal rigidity criterion under universal probes, and explicit block-weighting conditions for refinement invariance of the normalized lifted operator (Table~\ref{tab:novelty_comparison}).

\subsection{Beyond static Weight--Activity duality and unmasked linear preconditioning}
Relative to the static post-training Weight--Activity duality of Feng, Zhang, and Tu \cite{Feng2023}, we embed the bilinear WA relation directly into gradient-descent steps: isolating the pseudoinverse residual $\delta u_\perp$~\eqref{eq:orthogonal_WA_residual_GD} on external task probes $Q_r$, connecting it to range-projector rotation~\eqref{eq:image_projector_variation}, identifying the Riemannian activity step $(G^-)^{-1}b$~\eqref{eq:activity_riemannian_step}, and proving the WA conformal rigidity lemma~\eqref{eq:WA_conformal_rigidity}. Likewise, while sums of left and right matrix operators preconditioning end-to-end gradients appear in balanced deep linear networks (Arora, Cohen, and Hazan \cite{Arora2018}, Theorem~1), our multi-sample refinement~\eqref{eq:multisample_refined_deltaJ}--\eqref{eq:gradient_lifted_kernel} uncovers the sample-pair double mask $A_m^\lambda A_m^\mu$ ($\lambda\neq\mu$) together with testable source-closure and block-coherence conditions.

\subsection{NTK, K-FAC, DMFT, AGOP, and weight-Gram geometries}
The scalar NTK \cite{Jacot2018,Chizat2019} is recovered by probe contraction $K_r^{\mu\nu}=(\zeta^\mu)^T\mathcal{C}_r^{\mu\nu}\zeta^\nu$ \cite{Nordio2026N1}, whereas $\mathbf{C}_r$ keeps endpoint indices open. Unlike K-FAC \cite{Martens2015}, $\mathbf{K}_m$ in Eq.~\eqref{eq:gradient_lifted_kernel} is not a decoupled expectation approximation to the parametric Fisher matrix, but an exact first-order cross-sample operator generated by the Leibniz rule. Unlike infinite-width DMFT \cite{Bordelon2022}, we retain finite-width typed operator geometry. It is also instructive to contrast $\mathbf{C}_r$ with three related representation-geometry lines: (i) purely forward Riemannian pullback metrics on input/representation manifolds \cite{Brandon2026,ZavatoneVeth2026}; (ii) the Average Gradient Outer Product (AGOP) $\frac{1}{M}\sum_\mu\nabla_x f(x^\mu)\nabla_x f(x^\mu)^T$ of Radhakrishnan \textit{et al.} \cite{Radhakrishnan2024}, which captures task-aligned input sensitivity at the network endpoints without resolving internal layer cuts or cross-sample co-activation holonomies; and (iii) sequential feature linearization and gradient preconditioning via layerwise weight Grams studied by Cha \textit{et al.} \cite{Cha2026}, relative to which $\mathbf{C}_r=[\Sigma_r^{\mu\nu}\otimes T_r^{\mu\nu}]$ explicitly retains both sample indices and the tensor product of forward survival and backward error visibility on fixed endpoint spaces.

\begin{table}[htbp]
\centering
\small
\begin{tabular}{@{}p{3.5cm}p{5.1cm}p{6.3cm}@{}}
\toprule
\textbf{Reference line} & \textbf{Standard formulation} & \textbf{Distinctive element of present framework} \\
\midrule
Weight--Activity duality \cite{Feng2023} & Static dual perturbations around trained solutions & Dynamical residual $\delta u_\perp$ on external $Q_r$ and $\operatorname{Ran} J$ tilt; Riemannian activity step $(G^-)^{-1}b$; WA conformal rigidity lemma \\
\addlinespace
Deep linear preconditioning \cite{Arora2018} & Unmasked left/right matrix operators preconditioning $\dot{M}$ & Double-masked cross-sample lifted kernel $\mathcal{K}_m^{\lambda\mu}$ ($\lambda\neq\mu$), running $\eta_K$, and weighted source closure \\
\addlinespace
NTK / K-FAC / DMFT \cite{Jacot2018,Chizat2019,Martens2015,Bordelon2022} & Contracted sample kernel, decoupled Fisher factors, or infinite-width field closures & Finite-width endpoint lifted operator $\mathbf{C}_r=[\Sigma_r^{\mu\nu}\otimes T_r^{\mu\nu}]$ \cite{Nordio2026N1} keeping sample and endpoint indices open \\
\addlinespace
AGOP and weight-Gram views \cite{Radhakrishnan2024,Cha2026,Brandon2026,ZavatoneVeth2026} & Endpoint input gradient outer products, weight Grams, or forward pullback metrics & Cut-resolved bidirectional coupling $\Sigma\otimes T$ with cross-sample co-activation holonomies $\mathcal{H}_m^{\mu\nu}$ \\
\addlinespace
Dynamical Isometry \cite{Pennington2017} & Euclidean input--output singular spectrum near unity & Task-relative covariant conformality ($g_{\mathrm{L}}=\tau_{\mathcal{T}} g_{\mathcal{T}}$) compatible with anisotropic holonomies $\mathcal{H}_m^{\mu\nu}$ \\
\addlinespace
RG and spectral views \cite{Mehta2014,Martin2021,Liaw2025,HaggiMani2026} & Forward-only coarse-graining or empirical $W_r^T W_r$ tails & Invariance of normalized bidirectional lifted tensor under specified blocking and three-leakage taxonomy \\
\bottomrule
\end{tabular}
\caption{Positioning of the endpoint-lifted WA framework relative to major research lines.}
\label{tab:novelty_comparison}
\end{table}

\subsection{Dynamical isometry, depth RG, and the three-leakage closure taxonomy}
The apparent tension between Euclidean dynamical isometry \cite{Pennington2017} and symmetry breaking in feature learning is resolved by replacing global Euclidean isometry with covariant conformality on the critical bundle~\eqref{eq:covariant_WA_conformal_transport}--\eqref{eq:WA_target_metric_corollary}, while relational anisotropy persists in the cross-sample holonomies $\mathcal{H}_m^{\mu\nu}$. Relative to prior works on RG, criticality, and bulk--boundary decompositions in deep networks \cite{Mehta2014,Martin2021,Liaw2025,HaggiMani2026,Lee2025,Cai2025}, our framework coarse-grains the bidirectional lifted tensor $\widehat{\mathbf{C}}_{\mathcal{T}}$ and isolates three microscopic defects---(1) \emph{transverse WA leakage} $(\mathbb{I}-P_+)Q_r c$, (2) \emph{gating leakage} $\mathcal{L}_{r,m}^\mu=(\mathbb{I}-A_{r,m}^\mu)P_{r,m}$, and (3) \emph{residual-weighted source/lifted leakage}~\eqref{eq:source_dipole_closure}---which provide a sufficient and directly testable closure taxonomy for the target-active fixed-point sector.

\section{Immediate directions and numerical verification protocols}
\label{sec:direzioni_numeriche}

The analytical framework suggests seven falsifiable numerical protocols (using fixed evaluation probes, a documented external target sector, and synchronized reference frames across checkpoints, while logging mask and rank changes separately):
\begin{enumerate}
    \item \textbf{Support closure on external $Q_r$ and WA conformal rigidity test.} On probes with $Q_r c^\mu\neq 0$, track $e_\perp^\mu=\|(\mathbb{I}-P_{r,+}^\mu)Q_r c^\mu\|/\|Q_r c^\mu\|$ (recording $|\Delta^\mu|$ and batch cancellation separately), compare $\mathrm{D}P_+[\delta J]$ against observed $P_+$ motion at constant rank, and report $\|[G^-,P]\|_F$, $e_{\mathrm{conf}}=\|P G^- P-\tau P\|_F/(\tau\sqrt{\dim E})$, and multi-probe strain-map alignment~\eqref{eq:WA_metric_exactness_universal}.
    \item \textbf{Gating leakage test.} Measure $\ell_{r,m}^{\mu}=\|(\mathbb{I}-A_{r,m}^{\mu})P_{r,m}\|$ (and $\|(\mathbb{I}-A_r^\mu)Q_r\|$) and verify co-activation mask absorption~\eqref{eq:projected_coactivation_overlap} as leakage vanishes.
    \item \textbf{Residual-weighted source closure test.} Measure both $\|(\mathbb{I}-\mathbf{P}_{\mathcal{T}})\mathbf{d}_{r,\Delta}\|$ (comparing it with $\|(\mathbb{I}-\mathbf{P}_{\mathcal{T}})\mathbf{d}_r\|$) and the norms of the off-diagonal mixing blocks $\mathbf{P}_{\mathcal{T}}\mathbf{K}_m(\mathbb{I}-\mathbf{P}_{\mathcal{T}})$ and $(\mathbb{I}-\mathbf{P}_{\mathcal{T}})\mathbf{K}_m\mathbf{P}_{\mathcal{T}}$.
    \item \textbf{Cross-sample holonomy and scalar lifted-coherence test.} Track the internal-cut dependence of $\mathcal{H}_m^{\mu\nu}$, estimate the best scalar fits $a_{r,m}$ in Eq.~\eqref{eq:lifted_coherence} and $a_{r,m}^{\mathrm{grad}}$ in Eq.~\eqref{eq:gradient_lifted_coherence}, and report relative Frobenius residuals across diagonal and off-diagonal sample blocks.
    \item \textbf{Direct RG blocking and global block-weight test on $\widehat{\mathbf{C}}_{\mathcal{T}}$.} Measure $d_{\mathrm{RG}}(b,t)=\|\mathscr{R}_b[\widehat{\mathbf{C}}_{\mathcal{T}}(t)]-\widehat{\mathbf{C}}_{\mathcal{T}}(t)\|_F$ across blocking factors $b$, explicitly testing proportionality of the effective block multipliers $q_r=\sum_m w_{r,m}a_{r,m}$ against $w_r^{\mathrm{coarse}}$ alongside coupling renormalization.
    \item \textbf{Learning-rate running test.} Verify whether Eq.~\eqref{eq:learning_rate_renormalization} and canonical dynamical weights~\eqref{eq:canonical_block_weights} eliminate resolution dependence of the anisotropic source and functional output response.
    \item \textbf{Linearized blocking response test.} Estimate the linearized blocking spectrum around candidate invariant states \cite{Nordio2026N1}, including coupled perturbations along the three leakage channels.
\end{enumerate}

\section{Conclusion}
\label{sec:conclusione}

The geometric object characterizing the scale stability of representation learning is neither the local self-Gram $G^-$ alone nor $T$ or $\Sigma$ separately, but the normalized target-active lifted tensor $\widehat{\mathbf{C}}_{\mathcal{T}}$. Locally, gradient descent generates symmetric metric strains through the forward--backward dipole $u\otimes b$ and, in the shared-weight multi-sample setting, directly constructs the double-masked lifted superoperator $\mathbf{K}_m$; cross-sample correlations preserve relational anisotropy in the relative holonomies $\mathcal{H}_m^{\mu\nu}$ even when individual self-Grams become conformal on the critical bundle. Under channel and gradient-kernel lifted coherence, residual-weighted source closure, learning-rate renormalization, and proportional block-sum weights, the specified depth blocking preserves the normalized lifted tensor. Throughout, emergence of a task-aligned direction, out-of-sample predictive accuracy, and coarse-grained stability of the full lifted tensor remain distinct empirical properties to be tested independently rather than conflated. We conjecture that, when learned representations stabilize across depth scales, their normalized target-active lifted geometry approaches an anisotropic fixed point.

\end{document}